\documentclass[journal]{IEEEtran}
\usepackage[T1]{fontenc}
\usepackage{graphicx}
\usepackage{booktabs}
\usepackage{array}
\usepackage{tabularx}
\usepackage{xcolor}
\usepackage{cite}
\usepackage{url}
\usepackage[hidelinks]{hyperref}
\newcolumntype{L}[1]{>{\raggedright\arraybackslash}p{#1}}
\newcolumntype{Y}{>{\raggedright\arraybackslash}X}
\newcommand{\stepc}[1]{\textcircled{\scriptsize #1}}

\begin{document}
\bstctlcite{IEEEexample:BSTcontrol}
\title{Sovereign AI for 6G Wireless Networks: Reference Architecture, Measurable Indicators, and Empirical Trade-offs}

\author{Kapal~Dev, Sunder~Ali~Khowaja, and Joongheon Kim%
\thanks{K. Dev is with the Department of Computer Science, Munster Technological University, Cork, Ireland (e-mail: kapal.dev@ieee.org), J. Kim is with the Department of Electrical and Computer Engineering, Korea University, Seoul 02841, Korea (e-mail: joongheon@korea.ac.kr) and S. A. Khowaja is with the School of Computing, Dublin City University, Dublin, Ireland (e-mail: sunder.ali@ieee.org).}}
\markboth{}{}

\maketitle

\begin{abstract}
Operators of sixth-generation (6G) networks are expected to rely on external suppliers for artificial intelligence (AI) models, data, computing power and updates. In the sovereign AI frameworks we reviewed, we found little on how to measure an operator's control or how to replace a supplier. We define AI sovereignty as the measurable ability to retain control, verify compliance and replace external AI dependencies without unacceptable performance degradation. Our reference architecture SOVRA adds six functions and two reference points to O-RAN and 3GPP systems. Eleven indicators count control, verifiability and substitutability together with their cost. We apply them to real mobile traffic from Milan and Trentino. Across four test periods, isolation raises the forecasting error of a small domain by 14 to 32\%. Importing a partner model recovers more than half of this loss without exporting the domain's data. The imported model also has a lower error than local training in every small domain tested. Any operator could import such a model on its own, so we compare the same import without and with SOVRA. Without it, a poisoned update and an unsafe number format raise the error, and unauthorised requests succeed at a simulated A1 interface. With SOVRA, the model keeps its accuracy, openly unauthorised requests are blocked and a backup is ready when a supplier withdraws. 
\end{abstract}

\section{Introduction}
An operator can save energy by switching off spare carriers when little traffic is expected. Suppose the forecasts behind this decision come from an AI model hosted abroad, and one day the vendor withdraws access. The operator can then keep all carriers on and save nothing, or use a weaker forecast and risk overloading its cells. Such dependence matters more as 6G moves to be AI-native \cite{itu2023m2160}. In Open RAN, third-party xApps and rApps can already steer live traffic through the RAN intelligent controllers (RICs) \cite{polese2023oran}. The 3GPP core has functions of its own for training and serving models \cite{3gpp23288}.

A small operator that builds everything in-house pays in a different way. Its models are less accurate because it has little data, and its expensive hardware often sits idle. Our core message is that AI sovereignty in 6G is not technological isolation, but the measurable ability to retain control, verify compliance and replace external AI dependencies without unacceptable performance degradation.

Existing work covers parts of this problem. With federated learning (FL), raw data can stay local \cite{mcmahan2017fedavg}. The updates may still leak some of it \cite{zhu2019deepleakage}, and somebody else may run the aggregator. Work on digital sovereignty is mostly about policy \cite{pohle2020digital}. Three sovereign AI frameworks come close to ours (Table~\ref{tab:related}). Chetty et al. \cite{chetty2025sovereign} put verifiable control points inside the RICs. Soldani et al. \cite{soldani2026guaranteed} ask what an operator should own, federate or consume at each layer. Cruzes \cite{cruzes2026sovereignty} looks at AI data centres and optical transport in qualitative terms.

We reuse their twin-based gates, scoped agent identity and signed records. We add three things. The first is a set of counting rules for sovereignty. The second is a supplier exit that is rehearsed as a timed drill and either passes or fails. The third is a first measurement on real traffic of what sovereignty costs and of what SOVRA adds to a plain import. Our case study is the cell-load forecast behind carrier switch-off, because it ends in a decision that an operator can count.

\begin{table*}[!t]
\centering
\caption{Technical comparison with the closest sovereign AI frameworks.}
\label{tab:related}
\footnotesize
\renewcommand{\arraystretch}{1.12}
\begin{tabularx}{\textwidth}{L{2.35cm} L{3.05cm} L{3.7cm} L{3.75cm} Y}
\toprule
\textbf{Framework} & \textbf{Main point of control} & \textbf{Exit from a supplier} & \textbf{Evidence of compliance} & \textbf{What is quantified} \\
\midrule
Chetty et al. \cite{chetty2025sovereign} & xApps and rApps in both RICs; FL with privacy techniques & Open toolkits and interoperability to limit lock-in & Verifiable control points; auditable decisions & Qualitative analysis \\
Soldani et al. \cite{soldani2026guaranteed} & Own, federate or consume, decided per layer; agent tool platform & Contract terms: open interfaces, data access, right to migrate models & Decision records; twin-based gates; scoped agent identity & Service targets; evaluation dimensions, no sovereignty measurements \\
Cruzes \cite{cruzes2026sovereignty} & AI data centres, optical transport and energy & Adaptors around vendor-specific interfaces & Twin certificates; signed execution records & Per-layer qualitative criteria \\
\midrule
SOVRA (this article) & Policy engine and boundary gateway across O-RAN, O-Cloud and 3GPP core & Registered substitute for each model, rehearsed in timed drills & Attestation, signed lineage and audit logs & Eleven indicators, seven exercised in a case study and four in a prototype \\
\bottomrule
\end{tabularx}
\end{table*}

\begin{figure*}[!t]
\centering
\includegraphics[width=0.9\textwidth]{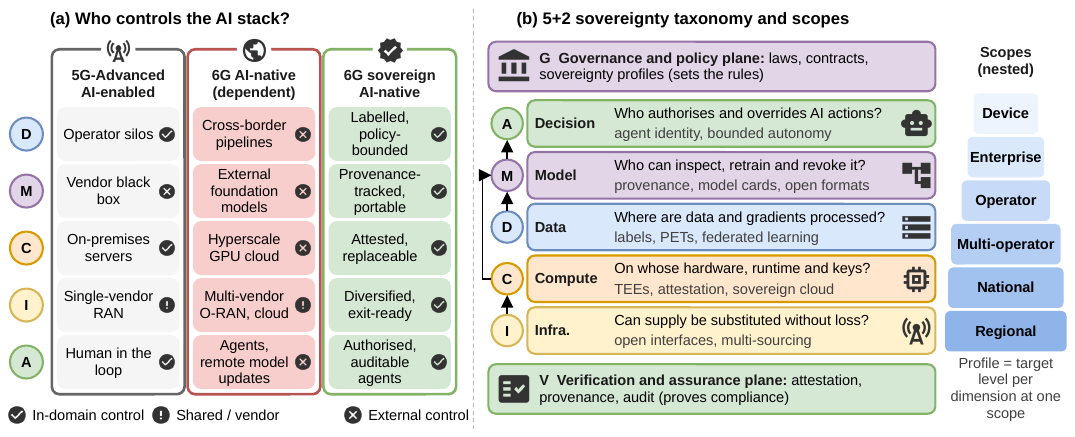}
\caption{(a) Who controls each AI asset in AI-enabled 5G-Advanced, dependent AI-native 6G and sovereign AI-native 6G. (b) The 5+2 taxonomy: five assets with their dependencies (PETs: privacy-enhancing technologies), governance and verification planes, and six scopes.}
\label{fig:taxonomy}
\end{figure*}

\section{What Sovereign AI Means in a Network}
For a wireless network, our definition means that a designated principal can set and enforce rules within a declared domain. The rules cover where AI data and models are processed and which infrastructure executes them. They also cover which AI-driven decisions may take effect. Verifiability means having evidence of compliance to show, and substitutability means a credible exit from any supplier.

Fig.~\ref{fig:taxonomy}(b) shows our 5+2 taxonomy of what can be controlled. Two of its assets are easily confused. Compute covers hardware, runtime and keys. Infrastructure is the supply of network equipment. We keep them apart because a data centre can stand on home soil while a foreign company manages its cloud. The governance plane holds the rules and the verification plane checks them.

A sovereignty profile sets the target level for each asset at a scope from one device to a region. It allows an operator to import a model or rent GPUs abroad. The condition is that the operator knows about the dependence, limits it and can reverse it.

\section{SOVRA: A Reference Architecture}
\begin{figure*}[!t]
\centering
\includegraphics[width=0.9\textwidth]{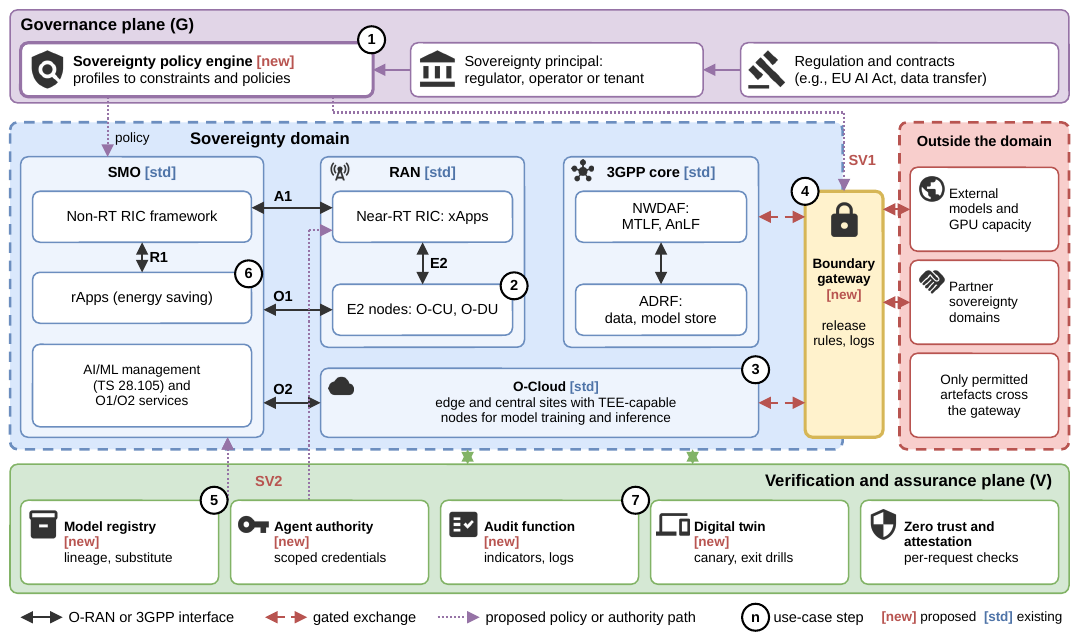}
\caption{SOVRA for one sovereignty domain, such as a national operator. Interface endpoints follow the O-RAN architecture (ETSI TS 103 982) and 3GPP TS 23.288. Functions marked [new] and reference points SV1 and SV2 are our proposals. Numbered steps follow the use case in Section V, where the attested training of step 3 is intended design.}
\label{fig:arch}
\end{figure*}

SOVRA (Fig.~\ref{fig:arch}) leaves every function and interface where the standards put it. In O-RAN \cite{polese2023oran}, the non-real-time RIC sits inside the service management and orchestration (SMO) framework. It serves rApps over R1 and guides the near-real-time RIC over A1. That RIC controls the O-CU and O-DU over E2. The SMO manages network functions over O1 and the O-Cloud over O2. In the 3GPP core \cite{3gpp23288}, the network data analytics function (NWDAF) separates model training (MTLF) from inference (AnLF).

\subsection{Six Proposed Functions}
The policy engine translates a profile into placement constraints and policies, which the SMO applies through its existing interfaces. The boundary gateway filters and logs whatever crosses the domain edge, much as 3GPP security proxies do for signalling. The model registry records the signed lineage, AI bill of materials (AI-BOM) and substitute of each imported model. The digital twin replays that model before release and rehearses supplier exits. The agent authority issues scoped credentials that can be revoked. The audit function computes the indicators from tamper-evident logs.

Two reference points are new. SV1 carries release rules from the policy engine to the gateway, and both RICs check an agent's authority over SV2. Today's interfaces only have to be extended. A1 needs a policy type, E2 and O1 need data labels and O2 needs attestation metadata.

\subsection{What Attestation Can and Cannot Prove}
With attestation, a trusted execution environment (TEE) can prove which code runs on which hardware. It cannot prove where the machine stands or whose law applies to the company running it. SOVRA therefore treats code, location and jurisdiction as three claims. Location rests on hardware keys registered at certified sites and on round-trip checks. Jurisdiction rests on an audit of the operating company, recorded as a signed claim that expires. A node counts as in-domain only while all three claims are valid. Even then, we check every request.

\subsection{When Things Go Wrong}
When policies conflict, life safety comes first and legal obligations come second. Among the remaining profiles, the strictest wins. We block and log anything an agent is not authorised to do, and an agent that keeps trying loses its credentials. Before a staged roll-out, we check an update's signature and run a canary test in the twin. Both lower the risk of a compromised update. If a supplier withdraws, the policy engine switches to the backup registered beforehand.

\begin{table*}[!t]
\centering
\caption{Proposed sovereignty indicators (not standardised KPIs) and their values for D3 with the imported model. All are ratios from 0 to 1 except the overheads. Higher is better, except for MER, EDI and the overheads. The input mark says whether a value rests on measured (M), declared (D) or modelled (Mo) inputs. None rests on attested inputs yet.}
\label{tab:kpis}
\footnotesize
\renewcommand{\arraystretch}{1.08}
\begin{tabularx}{\textwidth}{L{3.05cm} Y L{1.95cm} L{2.2cm} L{0.75cm} L{4.0cm}}
\toprule
\textbf{Indicator} & \textbf{Counting rule} & \textbf{Unit counted} & \textbf{Evidence source} & \textbf{Input} & \textbf{Value obtained} \\
\midrule
\multicolumn{6}{l}{Control: is processing where it should be, and can decisions be stopped?} \\
Local processing ratio (LPR) & Processing in the principal's own domain, over all processing & Bytes, parameters or requests & Gateway and placement logs & D & 1 for data and for inference (external service: 0 for data) \\
Authorised-domain processing ratio (ADPR) & As LPR, plus processing in other domains that the profile authorises & As LPR & As LPR & D & 1 for data and for models (external service: 0 for both) \\
Model artefact export ratio (MER) & Artefacts derived from in-domain data and processed outside, over all such artefacts & Parameters or bytes & Gateway logs, registry & D & 0 (external service and full sharing: 1; partial sharing: 0.45) \\
Decision controllability ratio (DCR) & AI actions that can be stopped or rolled back within their control-loop deadline, over all AI actions & Actions & Agent authority logs, override tests & M & 0.9 with 10\% of overrides delayed on purpose \\
\midrule
\multicolumn{6}{l}{Verifiability: can compliance be shown?} \\
Sovereignty policy compliance (SPC) & Executed events that comply with the active profile, over all executed events & Transfers and actions & Audit function & D & 1 from declared labels; 0.92 from true labels \\
Decision auditability ratio (DAR) & AI decisions with a complete and tamper-evident record, over those sampled & Decisions & Sampled audit logs & M & 1, with actions refused while the audit service was down \\
\midrule
\multicolumn{6}{l}{Substitutability: can the supplier be replaced?} \\
Model portability index (MPI) & Drills that re-host a model on another runtime within the target time and tolerance, over all drills & Drills & Digital twin & M & 1 in single precision; 0.57 in dynamic 8-bit; 0 in static 8-bit \\
External dependency index (EDI) & Weighted share of supply, update and operation controlled outside the domain & Weighted roles & AI-BOM & D & 0.33 with equal weights (external service: 1; full sharing: 0.67; partial sharing: 0.30; isolation: 0) \\
Infrastructure substitutability score (ISS) & Capacity that another supplier can take over within the target time, over capacity in use & RAN or compute capacity & Failover drills & M & 1 for policy control, in about 1~s \\
\midrule
\multicolumn{6}{l}{Price: what does the profile cost?} \\
Latency and energy overheads (LOH, EOH) & Relative increase per inference, against the same load and objective without the profile & Per cent & Twin comparison & Mo & LOH up to 2.6\%; EOH 13.0 to 15.0\% \\
\bottomrule
\end{tabularx}
\end{table*}

\section{Measuring Sovereignty}
The IMT-2030 capabilities say how well a network performs, but not who controls it. For that we propose the eleven indicators in Table~\ref{tab:kpis}. They follow three rules.

The first rule is to count only what can be observed in a stated unit. Numerator and denominator both come from logs or drills. We report LPR and ADPR separately for data, models and inference. In a single score, a model could leave unnoticed while the data stayed.

The second rule is to report each value with its profile, sample size and target times. Two values cannot be compared without them. The third rule is to mark what each value rests on. An input can be measured, attested, declared or modelled. Table~\ref{tab:kpis} gives the mark for each row. SPC shows why this matters, since the operator writes the profile and labels the data. A regulator can give SPC real weight by setting a minimum profile and having the labels sampled independently.

\section{Case Study: Who Pays for Sovereignty?}
\subsection{Scenario and Method}
Three operators serve a border region as domains D1, D2 and D3. Each needs next-hour cell-load forecasts so that an rApp can switch off spare capacity carriers and save energy. D3 is small and new, with one week of data. In Fig.~\ref{fig:arch}, D3's profile keeps raw data at home and allows model exchange only with D1 and D2 \stepc{1}. Telemetry is labelled at source \stepc{2}. Training is designed to run in attested TEEs \stepc{3}, a step that we have not implemented. The gateway releases only permitted artefacts \stepc{4}, and models are registered before use \stepc{5}. The rApp's authority is checked before a carrier is switched off \stepc{6}. The audit function and the twin report indicators and rehearse exits \stepc{7}.

We emulate the domains with disjoint cells from the Telecom Italia Milan dataset \cite{barlacchi2015milan}, using the hourly 20$\times$20-cell subset of Zhang et al. \cite{zhang2018stdensenet}. D1 has 100 cells and D2 has 60, each with 30 days of training targets. D3 has eight cells. The main test covers 2 to 15 December 2013. Each cell is scaled by its training maximum, and no test hour was used in training or scaling. The forecaster is a small neural network with two hidden layers of 32 units. It reads the past 24 hours and three calendar features. We train it by stochastic gradient descent with a learning rate of 0.03 and a batch size of 64.

We compare six ways to obtain D3's forecast. The external service pools raw data in an external cloud. In full sharing, the three domains average all layers over 120 federated rounds with D1 as aggregator. In partial sharing, they average only the first layer. D3 can also train alone, either with the same network or with a linear ridge regression tuned within the training week. Finally, D3 can import the model that D1 and D2 trained by FL and fine-tune it for 40 epochs. All networks otherwise train for 240 epochs. Results are means over 30 random seeds unless stated. Errors are mean squared errors divided by the variance of the test load (NMSE).

\begin{figure*}[!t]
\centering
\includegraphics[width=0.9\textwidth]{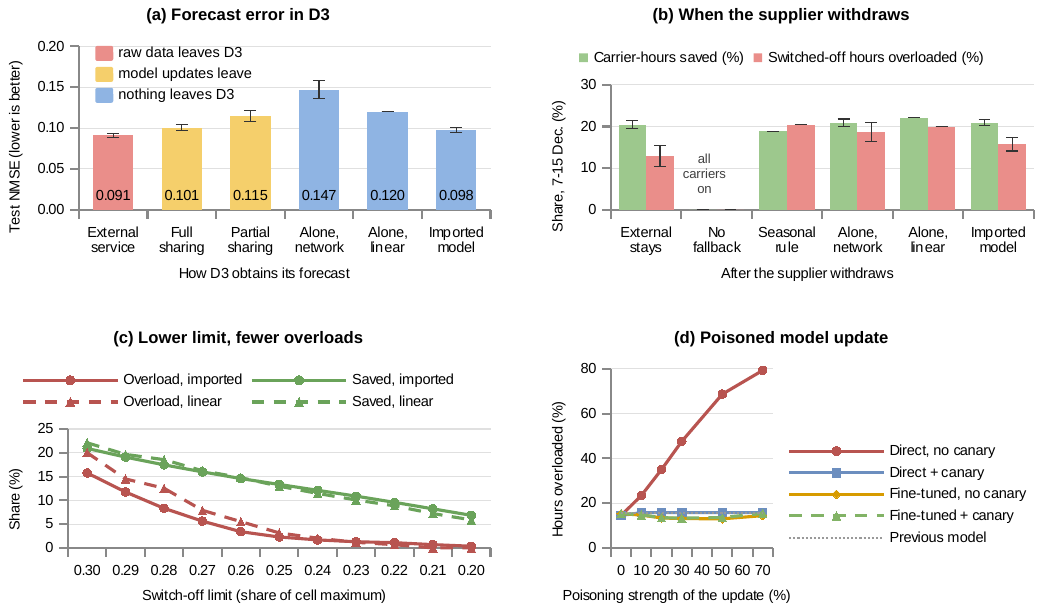}
\caption{Case study in the small domain D3 (30 seeds, error bars of one standard deviation). (a) Forecast error, coloured by what leaves the domain. (b) Carrier-hours saved and switched-off hours overloaded, with the external service in place and after it withdraws. (c) Lowering the switch-off limit trades savings for fewer overloads. (d) Switched-off hours overloaded after a poisoned update from a partner.}
\label{fig:case}
\end{figure*}

\subsection{Isolation Is Expensive, Importing Is Not}
The external service gives D3 its lowest error of 0.091, but it takes all of D3's raw data out of the authorised domains (Fig.~\ref{fig:case}(a)). The same network trained by D3 alone has 62\% more error. Part of this is undertraining, since one epoch gives D3 about 18 updates against about 1,800 for the pooled model. Training for 2,000 epochs reduces the penalty to 30\% (ten seeds). The linear model gives 32\%, which we take as the cost of isolation. Importing a partner model removes 75\% of that cost, and 66\% is already gone before fine-tuning.

The result holds at other times. We repeated the study in three further 14-day periods with three seeds each. They start on 25 November, 9 December and 16 December. The first two share seven days each with the main test, while the third shares none. Isolation cost 14 to 24\%, and importing recovered 53 to 73\% of it. The imported model beat every local model in all nine runs. More local data also helps, but slowly. The cost of isolation falls from 45\% with three days of history to 22\% with 21 days.

The result also holds in other places. With D1 and D2 in Milan and the small domain in Trento, isolation cost 30\% and importing closed 80\% of the gap. Without fine-tuning, it closed 44\%. Against the linear model, importing cut the error by 5 to 18\% in ten other small Milan domains and by 2 to 17\% in ten other Trentino domains.

Partners carry part of the price. D1 and D2 exchange full model updates, so each has an MER of 1 and an EDI of 0.67. In full sharing, D2's error fell by 4\% and D1's did not improve. An import agreement should therefore offer them something in return, such as payment or mutual backup. The operator learns that a small domain should import a model early and pay its partners fairly for it.

\subsection{Losing the Supplier}
The rApp switches off a carrier when the forecast load falls below a switch-off limit, set at 0.30 of the cell's training maximum. We call a switched-off hour overloaded if the actual load exceeds 0.30, so an overload is a missed forecast and not an outage. On 7 December the external service disappears. The imported model then saves 20.9\% of carrier-hours, and 15.7\% of the switched-off hours are overloaded (Fig.~\ref{fig:case}(b)). The external service would have overloaded 13.0\%, so losing the supplier costs 2.8 points. The other fallbacks cost at least 5.8 points.

The acceptable level is the operator's choice, and one setting controls it (Fig.~\ref{fig:case}(c)). Lowering the switch-off limit to 0.25 cuts overloads from 15.7\% to 2.3\% with the imported model. Savings fall from 20.9\% to 13.3\%. A spare carrier then sleeps three hours per day instead of five. Every 100~W of avoided carrier power saves about 0.3 instead of 0.5~kWh per carrier and day.

For users, the traffic at risk of lower throughput is the part above 0.30 in overloaded hours. With the imported model, it is 0.2\% of D3's traffic at the first limit and 0.01\% at the second. With the linear model, it is 0.25\% at the first limit.

Across the 20 other small domains, the imported model had a lower error than the linear model in all of them and fewer overloads in 11. In the main domain it had 3.0 points fewer than the isolated network (95\% confidence interval over seeds 2.2 to 3.8). The gap shrinks to about one point with 2,000 epochs.

A held model must also run elsewhere. We moved each of the 30 imported models from our own code to ONNX Runtime in three formats. A drill passes if it finishes within one hour, raises NMSE by at most 1\% and raises overloads by at most one point. All 30 models passed in single precision, and 17 passed with dynamic 8-bit conversion. None passed with static 8-bit conversion, for two reasons. Its number range was fixed on the training week and clipped the busiest 2.5\% of test hours. Calibrating on loads up to twice the training peak cut the mean rise in error over the full test from 25\% to 3\%. The wider range also made each 8-bit step coarser and only two models passed. With 16-bit activations and 8-bit weights, 18 passed in our own code. The operator learns to rehearse the exit in the number format it will deploy.

\subsection{Receiving a Poisoned Update}
Suppose a partner's update was trained on labels that understate busy hours by 10 to 70\%. Pushing it directly raises overloads from 15.8\% to between 23.4\% and 79.4\% (Fig.~\ref{fig:case}(d)). The canary replays the previous 48 hours. It rejects updates that raise the error by over 10\% or overloads by over two points. It stops every poisoned update in this range.

With only eight cells and 48 hours of evidence, it also rejects 7 of 30 clean updates. Its sensitivity grows with the strength of the attack. Of ten updates each, it rejected three at 1\% poisoning, seven at 3\% and all ten at 7\%. Fine-tuning in D3 adds a second layer and keeps overloads below 15\% from 10\% poisoning upwards. At 70\% poisoning the error still rises from 0.086 to 0.133. The operator learns to watch accuracy as well as overloads.

\begin{table*}[!t]
\centering
\caption{Importing the same model without and with SOVRA under the same problems (30 seeds). Both operators fine-tune every model before use. Errors cover 7 to 15 December and are relative to the untouched imported model.}
\label{tab:with}
\footnotesize
\renewcommand{\arraystretch}{1.12}
\begin{tabularx}{\textwidth}{L{2.7cm} L{3.1cm} Y Y}
\toprule
\textbf{Problem} & \textbf{SOVRA functions that act} & \textbf{Import without SOVRA} & \textbf{Import with SOVRA} \\
\midrule
Poisoned update (10 to 70\% strength) & Digital twin, model registry & Update goes into service and the error rises by up to 54\% & All 150 poisoned updates rejected, previous model stays in service \\
Unsafe number format (static 8-bit) & Digital twin, model registry & Error rises by 14\% without any warning & Drill picks dynamic 8-bit (17 models) or single precision (13 models), error unchanged \\
Both of the above (70\% strength) & Digital twin, model registry & Error rises by 69\% and savings fall to 18.7\% of carrier-hours & Error unchanged and savings stay at 20.6\% \\
Unauthorised requests & Policy engine, boundary gateway, agent authority, audit function & All 2,000 succeed, true SPC of 0.58 and DAR of 0 & None succeeds, true SPC of 0.92 and DAR of 1 \\
Supplier withdrawal & Policy engine, model registry & Seasonal rule until a model has been imported, with 20.4\% of switched-off hours overloaded and 1.0\% of traffic at risk & Registered backup takes over, with 15.7\% overloaded and 0.2\% of traffic at risk \\
\midrule
Price in normal operation & All & None & 3.4~ms per request, 7 of 30 clean updates rejected, switch-offs paused while the audit service is down \\
\bottomrule
\end{tabularx}
\end{table*}

\subsection{The Price of Staying Home}
We model a fast inference stream that follows D3's load and peaks at 60\% or 90\% of in-domain capacity. It can use an edge node, a sovereign cloud or an external cloud. Each site is a simple queue. We assume service rates of 400, 900 and 6,000 requests per second and round trips of 2, 9 and 28~ms. The assumed relative energy per request is 1.00, 0.79 and 0.62.

Fully in-domain inference costs at most 2.6\% more latency for an operator that minimises latency. An operator that minimises energy within a 20~ms hourly mean pays 13.0 to 15.0\% more energy, because it loses the most efficient site. In-domain capacity misses the 20~ms target in at most 3 of 336 hours. The operator learns that keeping inference at home costs mainly energy and very little time.

\subsection{A Running Prototype}
To test parts of SOVRA itself, we ran five of its functions as services in front of two unmodified A1 simulators from the O-RAN Software Community. In five runs, we mixed the forecaster's switch-off requests with injected violations. Of the 2,000 openly unauthorised requests, 1,500 had bad credentials, out-of-scope actions or unregistered models. The other 500 were prohibited data exports. SOVRA blocked them all at a median overhead of 3.4~ms per request. Every switch-off was refused while the audit service was down, so DAR stayed at 1. We delayed 10\% of overrides by 2~s against a 1~s deadline, and DCR reported exactly that loss as 0.9. When one RIC stopped, the other took over all active policies in about one second.

Two attacks got through, namely false forecasts sent with valid credentials and raw data mislabelled as models. The log missed the second and reported an SPC of 1 against a true value of 0.92. The operator learns that control at A1 costs a few milliseconds, while labels and forecasts need an independent check.

\subsection{What SOVRA Adds to an Import}
Any operator can import a model and fine-tune it. We therefore compared two operators that hold the same 30 imported models and meet the same problems (Table~\ref{tab:with}). The first fine-tunes every update it receives, converts models to static 8-bit without a drill and leaves A1 open. It has no backup registered. The second uses the SOVRA functions, with the model checks and the A1 checks run separately.

SOVRA does not make the imported model more accurate, but it keeps the accuracy that the import brought. Fine-tuning alone already holds overloads down after a poisoned update. The error still rises by up to 54\%, and by 69\% if the unsafe format is added. With SOVRA it stays where it was. After a supplier withdraws, both operators can end up with the same model. One has it ready, while the other runs on a seasonal rule until its import is done.

An operator could build each check alone. SOVRA defines where each one sits and lets them share one registry and one log. The operator learns that importing brings accuracy and that SOVRA protects it.

\subsection{How Far the Results Reach}
Table~\ref{tab:kpis} gives a value for every indicator, and its marks show how strong each one is. MPI is a full measurement. DCR, DAR and ISS were measured under faults that we injected. The other values follow from the design of each strategy, from declared labels or from assumed parameters. We have not tested the attestation, location and jurisdiction checks. The twin was a 48-hour replay for eight cells, and the traffic comes from one operator in 2013.

The drills also ran on larger forecasters. We repeated the import and the portability drill with about 20,000 parameters (five seeds) and 278,000 parameters (three seeds). Again, every imported model beat local training and passed in single precision, while none passed in static 8-bit. Telecom foundation models \cite{maatouk2025llm} and agents built on large language models \cite{xu2024llmagents} are far larger, and the same drill is the natural next test for them. The operator learns which numbers it should measure itself.

\section{What the Results Mean in Practice}
\subsection{For Network Operators}
In D3's place, we would import a model early, fine-tune it and compare it with a simple local model as our own data grows. We would register a substitute for every critical AI function and test it on the hardware and in the number format that it will really use. The contract should fix the switchover time, the acceptable performance drop and the right to the model weights. Data labels deserve an independent check before training, because a gateway acts on the label it is given.

\subsection{For Equipment and Software Vendors}
We ask vendors to calibrate 8-bit models on higher loads than they trained on and to offer 16-bit activations where rounding matters. They should state a tolerance for each precision. Reference inputs and outputs would let the operator repeat the test.

\subsection{For Cloud and Infrastructure Providers}
Inference at home cost more energy because the sovereign sites were less efficient. Providers can close that gap or pool sovereign capacity. Reporting location, attestation and energy per inference over O2 would let an operator verify what it pays for.

\section{Standardisation and Open Problems}
3GPP plans to approve the 6G work item in March 2027 and to freeze Release 21 Stage 3 in December 2028 \cite{kim2026rel21}. That leaves 2027 and 2028 for adding sovereignty hooks. 3GPP SA5 already covers model registration, emulation and loading in TS 28.105 \cite{3gpp28105}. EDI and MPI would also need attributes for origin, jurisdiction and designated substitute, which the Release 19 model class lacks. FL among NWDAFs is already part of TS 23.288. SA2 and SA3 could add domain labels and authorisation scopes on shared models to support LPR, ADPR and MER.

In O-RAN, WG2 could take on sovereignty policy types for A1 and credential scopes for R1. WG3 and WG10 could define the labels for E2 and O1, and WG6 the attestation metadata for O2. WG11 could specify the credential, override and audit requirements.

ETSI could add evidence grades and exit drills to its AI security baseline EN 304 223. In ITU, sovereignty could guide placement in Y.3172 pipelines.\ IMT-2030 evaluations could report LOH and EOH.

Several problems remain open. Audit functions from two vendors should agree. A partner should be able to take its contribution out of a shared model. Misuse of a valid agent scope should be noticed. Profiles should follow users through handover and roaming.

\section{Conclusion}
This article proposed eleven indicators that make control, verifiability and substitutability countable together with their price. SOVRA places the required functions without moving existing O-RAN or 3GPP interfaces. On real traffic, isolation was costly for a small domain in every test period. An imported model recovered more than half of that cost, even across regions. SOVRA kept that gain under a poisoned update, an unsafe number format and a supplier withdrawal. The next step is an O-RAN testbed with attestation, radio traffic and larger models. For 6G, the practical question is not whether an operator depends on others, but whether it can see, limit and end that dependence.

\section*{Acknowledgment}
The authors used Claude (Anthropic) to assist in drafting, restructuring, and editing the manuscript to improve grammar, clarity, readability, and overall English language quality.

\bibliographystyle{IEEEtran}
\bibliography{references}

\section*{Biographies}
\noindent\textbf{Kapal Dev} is a Lecturer/Assistant Professor in the Department of Computer Science, Munster Technological University, Ireland. His research covers secure and agentic AI, 6G wireless networks and cybersecurity. He chairs the IEEE ComSoc Technical Working Group on Industrial Communication Networks.

\vspace{4pt}
\noindent\textbf{Sunder Ali Khowaja} is an Assistant Professor in the School of Computing, Dublin City University, Ireland, and an Academic Collaborator with the ADAPT Centre. His research covers deep learning, computer vision and privacy preservation.

\vspace{4pt}
\noindent\textbf{Joongheon Kim} is a Professor of Electrical and Computer Engineering at Korea University, Seoul, South Korea. His research interests include artificial intelligence, wireless communications, autonomous networks, and quantum computing.

\end{document}